\documentclass[sigconf]{acmart}

\AtBeginDocument{%
  }

\copyrightyear{2027}
\acmYear{2027}
\acmDOI{XXXXXXX.XXXXXXX}
\acmConference[SIGIR '27]{Proceedings of the 50th International ACM SIGIR
  Conference on Research and Development in Information Retrieval}{July 19--24,
  2027}{San Jose, CA, USA}
\acmISBN{978-1-4503-XXXX-X/2027/07}
\usepackage{booktabs}
\usepackage{tabularx}
\usepackage{placeins}

\begin{document}

\title{One Model, Two Query Worlds: Unifying Keyword and Natural-Language Query Understanding at NetEase Cloud Music}

%% Industry track is NOT anonymous: list all authors here.

\author{Huiyun Liu}
\correspondingauthor
\authornotemark[2]
\email{hzliuhuiyun@corp.netease.com}
\affiliation{%
  \institution{NetEase Cloud Music}
  \city{Hangzhou}
  \country{China}}

\author{Zhongtian Hua}
\authornote{Both authors contributed equally to this research.}
\email{hzt1113@gs.zzu.edu.cn}
\affiliation{%
  \institution{Zhengzhou University}
  \city{Zhengzhou}
  \country{China}}
\affiliation{%
  \institution{NetEase Cloud Music}
  \city{Hangzhou}
  \country{China}}

\author{Cuirong Sun}
\authornote{Both authors contributed equally to this research.}
\email{suncuirong@corp.netease.com}
\affiliation{%
  \institution{NetEase Cloud Music}
  \city{Hangzhou}
  \country{China}}

\author{Hanrui Wang}
\email{wanghanrui@corp.netease.com}
\affiliation{%
  \institution{NetEase Cloud Music}
  \city{Hangzhou}
  \country{China}}

\author{Zhongqian Xie}
\email{hzxiezhongqian@corp.netease.com}
\affiliation{%
  \institution{NetEase Cloud Music}
  \city{Hangzhou}
  \country{China}}

\renewcommand{\shortauthors}{TODO et al.}

\begin{abstract}
NetEase Cloud Music serves short keyword queries via a BERT-based Main Search pipeline with limited rewriting, and natural-language requests via MusicMind using high-latency external LLMs weak on long-tail music entities. Unifying both faces three challenges: (1) asymmetric signals, as Main Search lacks expansion labels while MusicMind has sparse query-level consumption logs; (2) cross-source disparities in volume, difficulty, and annotation noise; and (3) misalignment between semantic plausibility and retrieval utility, where end-to-end RL risks degrading core parsing. We introduce \textbf{OneModel}, a self-hosted 4B generative model unifying core query parsing (intent, structured constraints, core keywords) and multi-path semantic expansion in one schema. It bridges both interfaces via verified broad-query expansion synthesis and gated consumption-prior retrieval, and injects catalog knowledge through music-domain continual pretraining (CPT) with a probe-guided curriculum that prioritizes hard examples while downweighting suspected noise. Finally, field-isolated Group Relative Policy Optimization (GRPO) restricts policy updates to expansion tokens while penalizing core-parsing drift, optimizing expansions with live retrieval and post-search consumption feedback. Offline, CPT and curriculum fine-tuning lift Main Search intent accuracy from 87.63\% to 93.20\% and MusicMind entity F1 by 2.30\% relative; field-isolated GRPO raises expansion consumption coverage from 13.68\% to 19.65\% while keeping Main Search core parsing stable. Online, OneModel boosts Main Search CTR by 0.32\% overall (+3.30\% on broad queries) within a $\sim 200$\,ms latency budget, and raises MusicMind Effective Consumption Rate by 19.18\% relative (28.37\% to 33.81\%) while cutting latency from 1--2\,s to $\sim 500$\,ms.
\end{abstract}



\maketitle

%% =====================================================================

\section{Introduction}

At NetEase Cloud Music, \textbf{Main Search} serves hundreds of millions of
short keyword queries daily, spanning exact track or artist lookups and broad,
exploratory queries such as ``jazz'' or ``Cantonese.'' Its deployed BERT-based
pipeline~\cite{bert19} handles intent classification and entity recognition
well, but relies on limited synonym rewriting that is brittle under
surface-form noise and incomplete prefixes~\cite{amazonmusic26,spotify23}.
In contrast, \textbf{MusicMind}, our natural-language search interface,
leverages external large language models (LLMs) to parse complex user
preferences and generate multi-path semantic expansions---for example, adding a
white-noise retrieval path for ``something to help me fall asleep''~\cite{zvuk26}.
However, MusicMind struggles with long-tail music entities~\cite{kandpal23,celma10}
and incurs high serving latency from external APIs. Although fewer than 1\% of
queries overlap verbatim between the two interfaces, their capabilities are
strongly complementary: Main Search needs semantic expansion for broad queries,
while MusicMind needs high-precision entity recognition and behavioral priors.
Moreover, maintaining two separate stacks doubles engineering overhead and
blocks latency reduction. Unifying both interfaces into a single self-hosted
generative model~\cite{qpone26,linkedinQU26} is therefore
compelling from both effectiveness and efficiency perspectives.

Unifying keyword and natural-language query understanding poses three core
challenges.
\textbf{First, supervision and behavioral signals are asymmetric.} Main Search
accumulates rich post-search consumption logs, yet its native annotations cover
only core parsing (intent, entities, and keywords) without expansion paths.
Conversely, MusicMind provides structured expansion targets, but lower traffic
and diverse phrasing leave sparse consumption observations per exact
query.
\textbf{Second, joint training must reconcile cross-source disparities.} The
two sources differ sharply in data volume, parsing difficulty, and label noise;
naive data pooling induces negative transfer and task
interference~\cite{yu20,tang20}, and fails to separate hard examples
worth emphasizing from noisy annotations~\cite{swayamdipta20,pleiss20}.
\textbf{Third, semantic plausibility does not guarantee retrieval utility, and
naive end-to-end alignment risks core-parsing drift.} Plausible expansions
can retrieve vastly different catalog tracks that miss actual post-search consumption~\cite{wu22,ma23}. Yet directly optimizing a unified model
with reinforcement learning (RL) for expansion quality risks degrading its
precision on core intent and entity parsing.

We introduce \textbf{OneModel}, a self-hosted 4B unified query understanding
model for both Main Search and MusicMind. Within a single structured schema,
OneModel jointly performs core query processing (intent, structured constraints,
and core keywords) and multi-path semantic
expansion. Our training framework directly
addresses the three challenges above:
(1) \emph{Bidirectional alignment} unifies both interfaces by synthesizing
verified expansion supervision for broad Main Search queries while injecting
Main Search consumption priors into MusicMind via gated
retrieval.
(2) \emph{Domain adaptation and dynamic curriculum} combine music-domain
continual pretraining (CPT) for long-tail catalog knowledge with a
probe-guided curriculum that upsamples hard examples per source while
downweighting suspected annotation noise.
(3) \emph{Field-isolated, retrieval-aligned Group Relative Policy Optimization
(GRPO)} executes generated
expansion paths against the production search index and rewards alignment with
post-search consumption while penalizing unexpanded
overlap. Crucially, it masks policy and KL updates
exclusively to expansion tokens and applies a guardrail penalty to prevent
core-parsing drift.

Our main contributions are as follows:
\begin{itemize}
  \item \textbf{Unified query understanding across heterogeneous search
  interfaces.} We train a single generative model for both keyword and
  natural-language music search, resolving cross-source disparities through
  bidirectional schema/feature alignment, music-domain CPT, and a probe-guided
  dynamic curriculum.

  \item \textbf{Field-isolated, retrieval-aligned query expansion.} We propose
  a field-isolated GRPO framework that optimizes expansion paths directly
  against catalog retrieval and real post-search consumption, isolating
  gradient updates to the expansion field while safeguarding core query
  parsing.

  \item \textbf{Industrial deployment and comprehensive evaluation.} We
  continually pretrain and post-train Qwen3.5-4B-Base and deploy OneModel
  in-house across both interfaces. Offline, CPT and curriculum fine-tuning
  improve Main Search intent accuracy from 87.63\% (deployed BERT) to 93.20\%
  and lift MusicMind entity F1 by 2.30\% relative ($0.7521 \rightarrow 0.7694$);
  field-isolated GRPO further boosts expansion consumption coverage from
  13.68\% to 19.65\% while keeping Main Search core parsing stable. In
  production A/B tests, OneModel increases Main Search CTR by 0.32\% overall
  (+3.30\% on broad queries) within a $\sim 200$\,ms latency budget, and raises
  MusicMind Effective Consumption Rate by 19.18\% relative
  ($28.37\% \rightarrow 33.81\%$) while cutting latency from 1--2\,s to
  $\sim 500$\,ms.
\end{itemize}

%% =====================================================================

\begin{figure*}[t]
    \centering
    \includegraphics[width=0.90\linewidth]{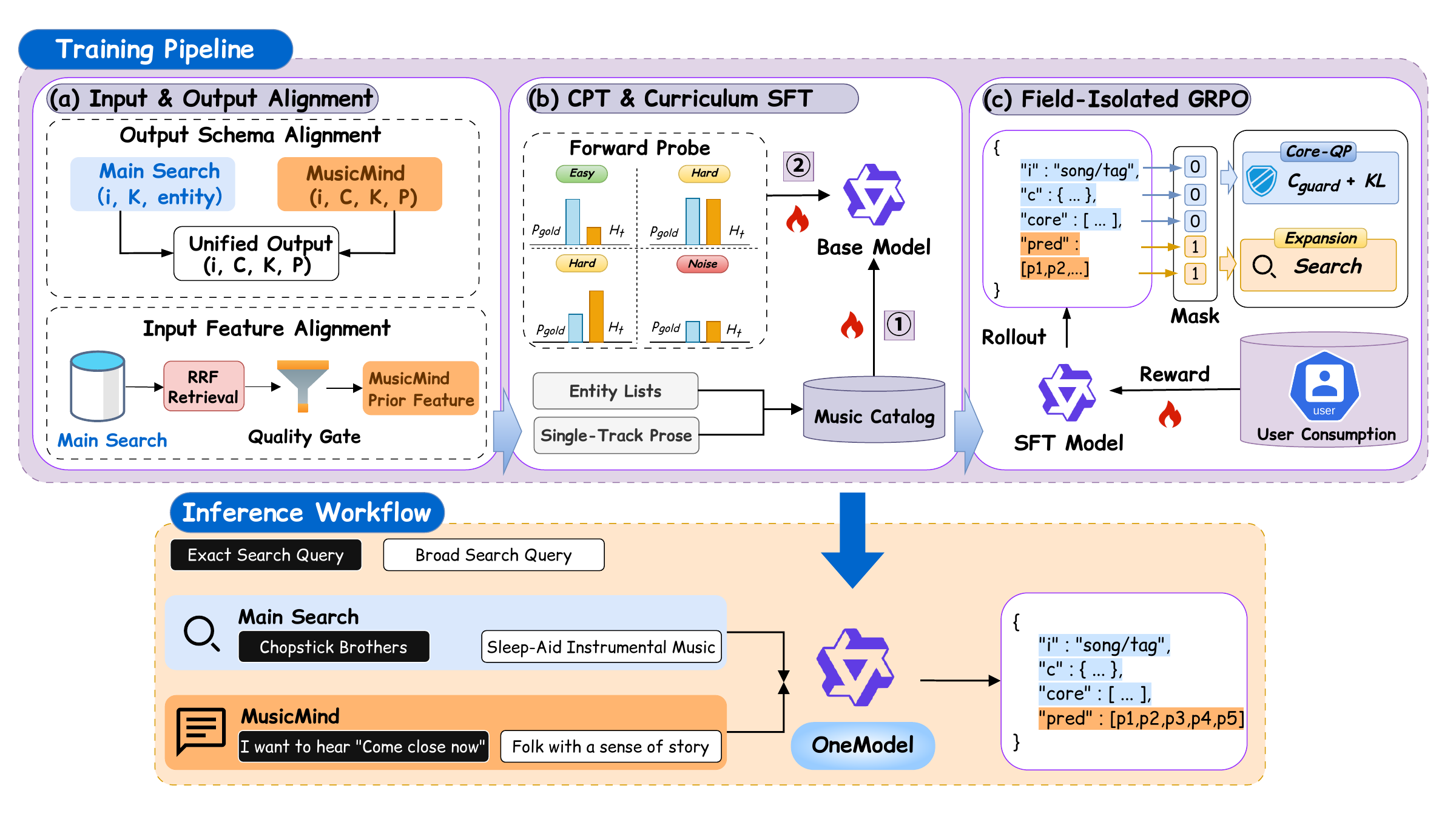}
    \caption{Overview of OneModel. Top: three-stage training via (a) bidirectional schema and gated feature alignment, (b) music-domain CPT and probe-guided curriculum SFT, and (c) field-isolated GRPO with retrieval and consumption feedback. Bottom: single-pass unified inference across Main Search and MusicMind.}
    \label{fig:overview}
\end{figure*}

\section{Unified Query Understanding and Curriculum Training}
\label{sec:unified}

\begin{table*}[t]
\centering
\caption{Schema unification example for \emph{``emotional instrumental''}
(translated), comparing native annotation, constructed SFT training target
(not a checkpoint prediction), and post-GRPO output. Fields are aligned for
comparison rather than shown in raw JSON; \texttt{instrumental} belongs to
\texttt{language} in our taxonomy.}
\label{tab:schema_example}
\footnotesize
\begin{tabularx}{\textwidth}{
  @{}>{\raggedright\arraybackslash}p{0.13\textwidth}
  >{\raggedright\arraybackslash}p{0.15\textwidth}
  >{\raggedright\arraybackslash}X
  >{\raggedright\arraybackslash}X@{}}
\toprule
\textbf{Field} &
\textbf{Native Annotation} &
\textbf{Constructed SFT Target} &
\textbf{Final Prediction (Post-GRPO)} \\
\midrule
Intent (\texttt{i}) & \texttt{tag} & \texttt{tag} & \texttt{tag} \\
Constraints (\texttt{c}) &
No entity labels &
\texttt{language}: \{\texttt{AND}: [instrumental]\};
\texttt{mood}: \{\texttt{AND}: [emotional\textbar{}touching\textbar{}tear-jerking]\} &
\texttt{language}: \{\texttt{AND}: [instrumental]\};
\texttt{mood}: \{\texttt{AND}: [emotional\textbar{}touching\textbar{}tear-jerking]\} \\
Core (\texttt{core}) & [emotional, instrumental] & [emotional, instrumental] & [emotional, instrumental] \\
\midrule
Expansions (\texttt{pred}) &
No expansion field &
$p_1$: \{\texttt{instrument}: [piano], \texttt{mood}: [emotional]\} \newline
$p_2$: \{\texttt{instrument}: [violin], \texttt{mood}: [lyrical]\} \newline
$p_3$: \{\texttt{style}: [soundtrack], \texttt{mood}: [touching]\} \newline
$p_4$: \{\texttt{language}: [instrumental], \texttt{mood}: [healing]\} &
$p_1$: \{\texttt{language}: [instrumental], \texttt{mood}: [tear-jerking], \texttt{instrument}: [piano]\} \newline
$p_2$: \{\texttt{language}: [instrumental], \texttt{mood}: [touching], \texttt{style}: [soundtrack]\} \newline
$p_3$: \{\texttt{language}: [instrumental], \texttt{mood}: [lyrical]\} \newline
$p_4$: \{\texttt{language}: [instrumental], \texttt{theme}: [BGM]\} \newline
$p_5$: \{\texttt{language}: [instrumental], \texttt{mood}: [healing]\} \\
\bottomrule
\end{tabularx}
\end{table*}

Given a query $q$ from either Main Search or MusicMind, \textbf{OneModel}
outputs a structured JSON response with four task fields:
\begin{equation}
  y = (i,\; \mathcal{C},\; \mathcal{K},\; \mathcal{P}),
\end{equation}
where $i$ is search intent, $\mathcal{C}$ (\texttt{c}) holds structured entity
and attribute constraints, $\mathcal{K}$ (\texttt{core}) holds core keywords,
and $\mathcal{P}$ (\texttt{pred}) is a list of expansion paths
$[p_1,\ldots,p_k]$ mapping attribute names to value lists. We call
$(i,\mathcal{C},\mathcal{K})$ the \textbf{core query processing (core-QP)}
fields and $\mathcal{P}$ the \textbf{expansion} field.
Figure~\ref{fig:overview} illustrates the three-stage pipeline detailed in
Sections~\ref{sec:alignment}--\ref{sec:grpo}.

\subsection{Unified Schema and Gated Feature Alignment}
\label{sec:alignment}

\paragraph{Output Schema Unification.}
We adopt MusicMind's structured schema as the shared output contract. For Main
Search queries with explicit entity slots (primarily exact lookups), we map
native intent to the shared taxonomy, convert entity type--value pairs into
$\mathcal{C}$, copy core keywords to $\mathcal{K}$, and set
$\mathcal{P}=\emptyset$. For broad Main Search queries lacking entity slots or
expansions, we apply MusicMind's LLM-based annotation pipeline to generate
candidate constraints and paths, retaining only candidates verified for
consistency and coverage against native core keywords and discarding
inconsistent ones. This supplies direct SFT supervision for $\mathcal{C}$ and
$\mathcal{P}$ on broad queries. For offline comparison against Main Search
baselines, a deterministic projection $\Pi_{\text{kw}}$ maps unified outputs
back to the native flat schema.

Table~\ref{tab:schema_example} exemplifies this on \emph{``emotional
instrumental''}: paths $p_1$--$p_3$ in the constructed SFT target omit
\texttt{instrumental} (risking vocal-track retrieval), whereas post-GRPO
preserves \texttt{instrumental} across all five paths and adds a
consumption-aligned \texttt{BGM} path while matching core-QP fields exactly.

\paragraph{Gated Input Feature Alignment.}
OneModel consumes the raw query with upstream entity-recall cues and historical
Main Search consumption (resource-type shares and top-consumed tracks, artists,
and playlists). Because exact-query logs are sparse in MusicMind, we inject
matched Main Search consumption features as behavioral priors (these summarize
the matched query, not observations of the current request). Specifically, we
use exact query matches when available; otherwise, we retrieve Main Search
candidates via TF-IDF and dense search fused with Reciprocal Rank Fusion
(RRF)~\cite{cormack09}. A semantic match passes only if it satisfies two
gates: (1) a \emph{quality gate}, requiring the same top-1 candidate under RRF
and after reranking by feature completeness; and (2) an
\emph{intent-alignment gate}, requiring broad intent on the matched Main
Search query whenever the MusicMind query is broad (identified via a
lightweight binary classifier at serving time). Priors are omitted if either
gate fails. For instance, a query for childhood TV theme songs might lexically
match the track \emph{Childhood}, whereas gated retrieval surfaces a
playlist-dominated prior guiding OneModel toward broad playlist intent. When
on-platform logs are sparse (e.g., long-tail or new releases), external data
serves as lower-priority supplementary evidence.

\subsection{Domain CPT and Probe-Guided Dynamic Curriculum}
\label{sec:curriculum}

\paragraph{Music-Domain Continual Pretraining.}
To strengthen long-tail catalog knowledge before SFT, we stratify the catalog
by popularity and continually pretrain Qwen3.5-4B-Base on $2.73\,\text{B}$
tokens using causal language modeling~\cite{gururangan20}. From cleaned track
metadata (title, artist, album, genre, language, year, lyricist, composer), we
synthesize: (1) \emph{single-track multi-template prose}, varying grammatical
subjects across documents to avoid template overfitting and support
bidirectional recall; and (2) \emph{entity-aggregation lists}, grouping
representative tracks by artist, album, and era to capture cross-track links.
We mix these with catalog descriptions, music reviews, encyclopedia text, and
general-domain data to mitigate catastrophic forgetting.

\paragraph{Probe-Guided Dynamic Curriculum.}
To handle cross-source disparities in volume, difficulty, and noise, we train
for one epoch on the native mixture, probe core-QP fields, and adapt Epoch~2
sampling. We probe only core-QP tokens because expansion generation is
one-to-many, making low gold-token probability unreliable for difficulty or
noise estimation.

\noindent\textbf{(1) Native-Distribution Training (Epoch~1).} We train one
pass over the mixed dataset without resampling. Core-QP decision tokens
receive higher loss weights than JSON delimiters, while expansion tokens keep
standard weights.

\noindent\textbf{(2) Single-Pass Forward Probe.} Immediately after Epoch~1
(before multi-epoch memorization of noisy labels sets in), we run a
gradient-free pass over the training set. For example $x_i$, let
$\mathcal{H}_i$ be the probed core-QP token positions. At each
$t\in\mathcal{H}_i$, we compute cross-entropy
$\ell_t = -\log p_{t,\text{gold}}$ and normalized top-$K$ entropy:
\begin{equation}
  H_t = -\frac{1}{\log K}
    \sum_{v\in\mathcal{V}_K(t)} \tilde{p}_{t,v}\log\tilde{p}_{t,v},
\end{equation}
where $\tilde{p}_{t,v}$ is the renormalized probability over the top-$K$ token
set $\mathcal{V}_K(t)$. Averaging $p_{t,\text{gold}}$ and $H_t$ across
$\mathcal{H}_i$ yields example-level gold probability $\bar{p}_i$ and
uncertainty $\bar{H}_i$. Intuitively, low $p_{t,\text{gold}}$ with high
entropy indicates a hard example, whereas low $p_{t,\text{gold}}$ with low
entropy indicates high confidence in an alternative token---a heuristic for
suspected label noise, not proof of an annotation error. Given thresholds
$(\tau_p,\tau_H)$ and looser $(\tau'_p,\tau'_H)$, we flag $x_i$ as
\emph{suspected noisy} when:
\begin{equation}
  (\bar{p}_i<\tau_p \;\land\; \bar{H}_i<\tau_H)
  \;\lor\;
  (r_i\ge\rho \;\land\; \bar{p}_i<\tau'_p \;\land\; \bar{H}_i<\tau'_H),
\end{equation}
where $r_i$ is the fraction of probed tokens with $p_{t,\text{gold}}<\tau_p$
and $H_t<\tau_H$ (preventing localized field errors from being diluted by
sequence averaging). Suspected noisy examples are excluded from upsampling and
softly downweighted in the loss rather than discarded, preserving genuine
long-tail hard cases. For remaining examples, we compute a focal-style
difficulty score:
\begin{equation}
  d_i = \frac{1}{|\mathcal{H}_i|}
    \sum_{t\in\mathcal{H}_i}\ell_t(1-p_{t,\text{gold}}).
\end{equation}

\noindent\textbf{(3) Curriculum Reinforcement and Annealing (Epoch~2).} We set
separate hard-example quotas per source so high-volume Main Search does not
crowd out MusicMind, rank eligible examples by $d_i$, and upsample hard cases
via intent-stratified sampling. Resampling ratios and token loss weights are
gradually annealed back to the native distribution and uniform weighting by
the end of training to preserve calibration.

\section{Field-Isolated Retrieval-Aligned GRPO}
\label{sec:grpo}

While SFT supervises expansion format and semantics, annotated paths do not
reveal which catalog tracks they actually retrieve or whether those tracks
match post-search consumption. We therefore apply \textbf{field-isolated,
retrieval-aligned Group Relative Policy Optimization (GRPO)} to
optimize expansion paths against live index retrieval and real consumption,
while isolating gradient updates from core-QP fields.

\subsection{Consumption-Aligned Reference Construction}

We sample broad-intent queries suited for multi-path expansion from historical
\textbf{Main Search} logs, where post-search consumption is dense; under the
unified schema, the learned expansion policy transfers directly to broad
MusicMind requests. For each query $q$, we build two track reference sets:
\begin{itemize}
  \item \textbf{Observed Consumption Set ($C_q$).} Tracks with valid
  post-search consumption (clicks followed by meaningful playback) after $q$.
  Given each track's effective-click count $c_{\mathrm{eff}}(q,s)$, we assign
  normalized weights:
  \begin{equation}
    w_s = \frac{c_{\mathrm{eff}}(q,s)}{\max_{s'\in C_q} c_{\mathrm{eff}}(q,s')}
    \in (0,1].
  \end{equation}

  \item \textbf{Unexpanded Baseline Set ($B_q$).} Top catalog tracks
  retrieved using only the primary constraints $\mathcal{C}_{\text{SFT}}$ from
  the frozen SFT checkpoint $\pi_{\text{SFT}}$'s deterministic prediction $y_{\text{SFT}}$
  (without expansions), serving as the overlap reference.
\end{itemize}

\subsection{Retrieval-Aligned Composite Reward}

For each query $q$, the behavior policy $\pi_{\text{old}}$ samples $G=8$ rollouts
$\{y_1,\ldots,y_G\}$. Given a rollout $y$ with $k$ expansion paths, we
canonicalize and execute the first $\min(k,L)$ paths (with retrieval budget
$L=5$) against the search index $\mathcal{R}$, obtaining candidate sets
$D_j=\mathcal{R}(p_j)$. We merge them into a deduplicated union $U(y)$, so a
track retrieved by multiple paths earns consumption credit only once, and
record the number of effective paths returning non-empty results
($D_j\neq\emptyset$) as $n_{\text{eff}}(y)$. Let $h(q,y)$ denote the weighted
consumption match between $U(y)$ and $C_q$. The composite reward for a
schema-valid rollout with $U(y)\neq\emptyset$ is:
\begin{equation}
\begin{aligned}
  R(q,y) ={}& h(q,y)
    - \beta\frac{|U(y)\cap B_q|}{|U(y)|} \\[2pt]
  & - \gamma\!\left(1-\frac{|U(y)\cap C_q|}{|U(y)|}\right) \\[2pt]
  & - \lambda n_{\text{eff}}(y) - \eta\max(0,k-L) \\[2pt]
  & - P_{\text{sim}}(y) - C_{\text{guard}}(y),
\end{aligned}
\label{eq:reward}
\end{equation}
where $h(q,y)=\sum_{s\in U(y)\cap C_q} w_s$,
$\beta,\gamma,\lambda,\eta>0$ balance the terms, and $C_{\text{guard}}(y)$ is
the core-QP guardrail penalty (defined in Section~\ref{sec:fi-po}); rollouts that are schema-invalid or retrieve an empty union ($U(y)=\emptyset$) are excluded from advantage normalization.

\paragraph{Retrieval and Efficiency Terms.}
The first term rewards weighted matches to observed consumption. The $\beta$
term penalizes overlap with $B_q$ (tracks in $C_q\cap B_q$ still earn
consumption credit, balancing relevance with novelty). The $\gamma$ term
penalizes tracks absent from $C_q$; because logs are sparse, absence from
$C_q$ is an imperfect proxy rather than verified irrelevance. The $\lambda$ and
$\eta$ terms discourage unproductive active paths and penalize paths beyond
the retrieval budget $L$.

\paragraph{Copy-Constraint Penalty.}
An expansion path that merely restates the primary constraints retrieves
tracks already covered by the unexpanded query and adds no value. We penalize
such copying via Jaccard similarity between the flattened attribute--value pair
sets of each generated path $p_j$ and the rollout's primary constraints
$\mathcal{C}(y)$:
\begin{equation}
  P_{\text{sim}}(y) = \sum_{j=1}^{k}
    \max\!\left(0,\; \frac{J_j - \tau}{1 - \tau}\right),
\end{equation}
where $J_j\in[0,1]$ is the Jaccard similarity, set to $0$ when either set is
empty. The threshold $\tau\in(0,1)$ controls tolerated overlap: paths with
$J_j\le\tau$ incur no penalty, while those above $\tau$ are penalized
proportionally and reach $1$ at exact duplication. This penalty covers all $k$
generated paths, including those beyond the retrieval budget.

\subsection{Field-Isolated Policy Optimization}
\label{sec:fi-po}

\paragraph{Valid-Only Group Normalization.}
Let $V_q\subseteq\{1,\ldots,G\}$ be the subset of schema-valid rollouts $y_i$ with a non-empty retrieval union ($U(y_i)\neq\emptyset$).
Because SFT already yields high schema
validity, excluding malformed or empty-retrieval rollouts prevents extreme
outliers from distorting the group mean $\mu_{V_q}$ and sample standard
deviation $\sigma_{V_q}$ over $V_q$:
\begin{equation}
  A_i =
  \begin{cases}
    \dfrac{R(q,y_i)-\mu_{V_q}}{\sigma_{V_q}+\epsilon}, & i\in V_q,\;|V_q|\ge 2,\\[6pt]
    \dfrac{R(q,y_i)}{1+\epsilon}, & i\in V_q,\;|V_q|=1,\\[4pt]
    0, & \text{otherwise},
  \end{cases}
\end{equation}
where $\epsilon>0$ ensures numerical stability.

\paragraph{Expansion-Only Masking.}
Following token-level loss masking in search RL~\cite{searchr1}, we apply a
binary mask $m_{i,t}\in\{0,1\}$ that equals $1$ only on expansion tokens
($\mathcal{P}$) and $0$ on all core-QP tokens. Both the clipped GRPO surrogate
and KL regularization toward $\pi_{\text{SFT}}$ are masked to expansion tokens:
\begin{equation}
\begin{aligned}
  \mathcal{J}_{\text{FI-GRPO}}(\theta)
  ={}& \mathbb{E}\!\left[\frac{1}{Z}\sum_{i=1}^{G}\sum_{t=1}^{|y_i|}
    m_{i,t}\,\mathcal{L}_{i,t}(\theta)\right], \\
  \mathcal{L}_{i,t}(\theta)
  ={}& \min\!\big(\rho_{i,t}A_i,\,\bar{\rho}_{i,t}A_i\big)
    - \beta_{\text{KL}}\,\mathbb{D}_{\text{KL}}(\pi_\theta\|\pi_{\text{SFT}})_{i,t},
\end{aligned}
\label{eq:fi-grpo}
\end{equation}
where $\rho_{i,t}$ is the token importance ratio between $\pi_\theta$ and
$\pi_{\text{old}}$, $\bar{\rho}_{i,t}$ is its version clipped to
$[1-\varepsilon,1+\varepsilon]$, $Z$ is the total number of active expansion
tokens, and $\mathbb{D}_{\text{KL}}(\pi_\theta\|\pi_{\text{SFT}})_{i,t}$ is the
token-level KL divergence at step $t$. Core-QP tokens thus receive neither a
policy-loss nor a KL term.

\paragraph{Anti-Hacking Core-QP Guardrail.}
Masking alone does not fully protect core-QP parsing, because parameters are
shared and expansion tokens are conditioned on the sampled prefix (as rollouts
are decoded end-to-end as at serving time). If a rollout drifts on core-QP by rewriting $\mathcal{C}(y)$ to evade
$P_{\text{sim}}$ or altering the intent to shift conditioning, it could still
accumulate a high reward, and its positive advantage would then reinforce
off-distribution expansion behavior under a corrupted prefix. We therefore
penalize any rollout whose canonicalized core-QP fields $\Phi(y)$ differ from
those of the frozen SFT prediction:
\begin{equation}
  C_{\text{guard}}(y) =
  c_{\text{guard}}\,\mathbb{I}\big[\Phi(y)\neq\Phi(y_{\text{SFT}})\big],
\end{equation}
where $c_{\text{guard}}>0$ is a fixed penalty and $\mathbb{I}[\cdot]$ is the
indicator function. Together with $m_{i,t}=0$, the guardrail suppresses the advantage of drifted rollouts without granting core-QP tokens any direct
gradient. Since shared weights may still induce indirect drift, we verify
pre- vs.\ post-GRPO core-QP stability on both Main Search and MusicMind
benchmarks in Section~\ref{sec:exp}.

%% =====================================================================
%% =====================================================================
\section{Experiments}
\label{sec:exp}

We evaluate OneModel offline and online across both search interfaces, testing
core parsing accuracy (Section~\ref{sec:exp-ner}), component ablations
(Section~\ref{sec:exp-ablation}), retrieval-aligned expansion quality and
core-QP stability under GRPO (Section~\ref{sec:exp-exp}), and production A/B engagement and latency (Section~\ref{sec:exp-online}).

\subsection{Experimental Setup}
\label{sec:exp-proto}

\paragraph{Datasets.}
The \textbf{Main Search} benchmark comprises $164{,}075$ training queries with
native annotations spanning eight intents, six entity types, and keywords.
Its human-annotated test set totals $15{,}629$ queries across Test1 ($3{,}682$
uniformly sampled queries) and Test2 ($11{,}947$ low-efficiency queries spanning
head, mid-frequency, and long-tail traffic).
The \textbf{MusicMind} benchmark contains $120{,}863$ training queries and
$5{,}000$ held-out test queries, annotated by an external teacher LLM across
$12$ conversational intents, entity spans, structured attribute--value
constraints, keywords, and expansion paths.

\begin{table*}[!t]
  \centering
  \caption{Overall core-QP comparison and ablation study aligned with Sections~\ref{sec:alignment} and~\ref{sec:curriculum}, evaluated on Main Search ($n=15{,}629$) and MusicMind ($n=5{,}000$). Best results within each ablation block are in bold.}
  \label{tab:ablations}
  \small
  \setlength{\tabcolsep}{2.5pt}
  \begin{tabularx}{\textwidth}{@{}>{\raggedright\arraybackslash}Xcccc@{\hspace{8pt}}cccc@{}}
    \toprule
    & \multicolumn{4}{c}{\textbf{Main Search}} & \multicolumn{4}{c}{\textbf{MusicMind}} \\
    \cmidrule(lr){2-5}\cmidrule(lr){6-9}
    Variant & \shortstack{Intent\\(\%)} & \shortstack{Ent.-type\\F1} & \shortstack{Ent.-name\\F1} & \shortstack{Keyword\\F1} & \shortstack{Intent\\(\%)} & \shortstack{Entity\\F1} & \shortstack{Constr.\\F1} & \shortstack{Usability\\(100)} \\
    \midrule
    \multicolumn{9}{@{}l}{\textit{Baselines (Native Schemas)}} \\
    Deployed BERT & 87.63 & 0.8578 & 0.8868 & 0.8459 & -- & -- & -- & -- \\
    Naive multitask (native inputs \& schemas) & 91.68 & 0.9136 & 0.9329 & 0.9207 & 90.20 & 0.7521 & 0.5903 & 83.06 \\
    \midrule
    \multicolumn{9}{@{}l}{\textit{Unified Schema and Gated Feature Alignment}} \\
    Main Search-only SFT  & 91.72 & 0.9050 & \textbf{0.9270} & 0.9122 & 62.80 & 0.3188 & 0.2853 & -- \\
    Unified schema, unaligned inputs & 88.80 & 0.8668 & 0.9006 & 0.8907 & \textbf{90.40} & 0.7086 & \textbf{0.5919} & 81.26 \\
    w/o entity recall, consumption \& external data & 86.99 & 0.8580 & 0.8958 & 0.8850 & 89.20 & 0.7348 & 0.5852 & -- \\
    Direct SFT (aligned inputs, base backbone) & \textbf{92.17} & \textbf{0.9066} & 0.9265 & \textbf{0.9133} & 87.60 & \textbf{0.7617} & 0.5866 & \textbf{83.09} \\
    \midrule
    \multicolumn{9}{@{}l}{\textit{Music-Domain CPT and Probe-Guided Curriculum (over Direct SFT)}} \\
    + Dynamic curriculum (base backbone) & 92.85 & 0.9118 & 0.9281 & 0.9137 & 89.40 & \textbf{0.7730} & 0.6014 & 83.07 \\
    + Music-domain CPT (direct SFT) & 93.02 & 0.9122 & 0.9311 & 0.9187 & 88.80 & 0.7304 & 0.5953 & \textbf{83.56} \\
    + Music-domain CPT + curriculum (\textbf{OneModel}) & \textbf{93.20} & \textbf{0.9164} & \textbf{0.9331} & \textbf{0.9204} & \textbf{90.60} & 0.7694 & \textbf{0.6033} & 83.23 \\
    \bottomrule
  \end{tabularx}
  
  \vspace{8pt}
  \caption{Main Search core-QP results on Test1 (uniform) and Test2 (mid/long-tail).}
  \label{tab:main-stratified}
  \small
  \setlength{\tabcolsep}{3.5pt}
  \begin{tabularx}{\textwidth}{>{\raggedright\arraybackslash}p{0.24\textwidth}*{4}{>{\centering\arraybackslash}X}@{\hspace{12pt}}*{4}{>{\centering\arraybackslash}X}}
    \toprule
    & \multicolumn{4}{c}{\textbf{Test1}: Uniform sampling} & \multicolumn{4}{c}{\textbf{Test2}: Mid/long-tail} \\
    \cmidrule(lr){2-5}\cmidrule(lr){6-9}
    Model & \shortstack{Intent\\(\%)} & \shortstack{Entity\\type F1} & \shortstack{Entity\\name F1} & \shortstack{Keyword\\F1} & \shortstack{Intent\\(\%)} & \shortstack{Entity\\type F1} & \shortstack{Entity\\name F1} & \shortstack{Keyword\\F1} \\
    \midrule
    Deployed BERT & 88.00 & 0.9105 & 0.9113 & 0.9025 & 87.52 & 0.8415 & 0.8792 & 0.8284 \\
    Naive multitask & 90.63 & 0.9262 & 0.9245 & 0.9389 & 92.01 & 0.9100 & \textbf{0.9354} & \textbf{0.9111} \\
    \textbf{OneModel} & \textbf{90.85} & \textbf{0.9359} & \textbf{0.9344} & \textbf{0.9437} & \textbf{93.93} & \textbf{0.9107} & 0.9327 & 0.9080 \\
    \bottomrule
  \end{tabularx}
\end{table*}

\paragraph{Baselines and QP Metrics.}
We compare OneModel against a \textbf{Naive multitask} baseline that
fine-tunes Qwen3.5-4B-Base on a simple mixture of both datasets while retaining
each interface's native input prompt and output schema (without schema
unification, gated input alignment, music-domain CPT, or curriculum
resampling).
On Main Search, unified outputs are projected onto the native schema via
$\Pi_{\text{kw}}$ (Section~\ref{sec:alignment}) and evaluated against the
deployed multitask BERT~\cite{bert19} parser using exact-match intent accuracy
and micro-F1 on entity types, deduplicated entity spans, and keywords.

On MusicMind, we evaluate predictions against teacher references across
\texttt{i}, \texttt{c}, \texttt{core}, and \texttt{pred}, reporting exact-match
intent accuracy (\texttt{i}), JSON legality, and corpus-level micro-F1 over
recursively flattened, deduplicated \texttt{(path, value)} atoms:
\textbf{Entity F1} covers the six entity dimensions in \texttt{c},
\textbf{Constraint F1} covers the full constraint tree \texttt{c},
\textbf{Keyword F1} covers \texttt{core}, and \textbf{Expansion Fidelity}
covers \texttt{pred} (tracked under RL). We also report a reference-free
$100$-point \textbf{usability scorecard} combining Compliance ($45$ points for
valid JSON, valid intent, and required core fields), Query Coverage ($30$
points, input character-bigram coverage by keywords and constraint values), and
Input Grounding ($25$ points, fraction of keywords and constraint values
matching an input substring or $\ge 0.6$ character-bigram overlap).

\paragraph{Expansion, End-to-End, and Online Metrics.}
We evaluate broad-query expansion on $1{,}000$ held-out queries given the
observed consumption set $C_q$, unexpanded baseline set $B_q$, and retrieval
union $U$ (short for $U(y)$). \textbf{Expansion consumption coverage} averages
$\sum_{s\in U\cap C_q} w_s / \sum_{s\in C_q} w_s$ across all queries ($0$ if
$U=\emptyset$). Complementary metrics include \textbf{overlap rate} with
$B_q$ ($|U\cap B_q|/|U|$), \textbf{noise rate} ($1 - |U\cap C_q|/|U|$),
\textbf{path diversity} (one minus mean pairwise Jaccard similarity over
flattened path attribute--value sets), distinct attribute dimensions, and
effective paths returning non-empty results (up to $L=5$).
For end-to-end MusicMind quality, an LLM judge~\cite{zheng23,asitwas26} rates
$600$ production-sampled queries on a $5$-point scale against the deployed
prompt chain (a Main Search check followed by an external LLM).
Online A/B tests measure relative CTR and CVR lifts on Main Search, and
Effective Consumption Rate (valid consumptions divided by recommended song-card
impressions) on MusicMind.

\paragraph{Implementation Details.}
We initialize OneModel from Qwen3.5-4B-Base. Music-domain CPT runs on
$2.73\,\text{B}$ tokens ($\text{lr}=1\times 10^{-5}$, $\text{batch}=256$
sequences of length $4{,}096$).
Curriculum SFT trains for two epochs ($\text{lr}=2\times 10^{-4}$,
token-budget micro-batch of $2{,}048$ tokens, max $16$ examples, with $8$
gradient accumulation steps);
the Epoch~1 probe uses top-$K=8$ with thresholds
$(\tau_p,\tau_H)=(0.03,0.22)$,
$(\tau'_p,\tau'_H)=(0.45,0.35)$, and $\rho=0.5$,
flagging $0.06\%$ of Main Search and $0.03\%$ of MusicMind
examples as suspected noisy (loss weight $0.5$).
For GRPO training, we sample $9{,}768$ broad-intent Main Search queries
($1{,}000$ held out for validation), retrieve up to $50$ tracks per path $D_j$
(up to $L=5$ paths) and $200$ tracks for $B_q$, and set $\beta=0.1$,
$\gamma=1.0$, $\lambda=0.03$, $\eta=0.2$, $\tau=0.8$, $c_{\text{guard}}=0.5$,
$\beta_{\text{KL}}=0.015$, and $\varepsilon=0.2$.
For production serving, OneModel is quantized to INT4 (\texttt{vLLM}).

\subsection{Core Query Processing Performance}
\label{sec:exp-ner}

\paragraph{Main Search.}
Table~\ref{tab:ablations} shows that OneModel substantially outperforms the
deployed BERT parser across all four core-QP metrics, lifting overall intent
accuracy by $+5.57$\,pp ($87.63\% \rightarrow 93.20\%$) and boosting
entity-type, entity-name, and keyword F1 by $4.6$--$7.5$\,pp. Compared with
Naive multitask training, OneModel matches its strong span-extraction F1 while
adding $+1.52$\,pp in intent accuracy ($91.68\% \rightarrow 93.20\%$),
indicating that music-domain CPT and curriculum sampling primarily sharpen
intent disambiguation rather than surface span boundary matching.

The stratified breakdown (Table~\ref{tab:main-stratified}) reveals that these
gains are driven by long-tail robustness. Moving from uniform traffic (Test1)
to mid/long-tail queries (Test2), deployed BERT degrades sharply---losing
$6.90$\,pp in entity-type F1 and $7.41$\,pp in keyword F1---whereas OneModel
holds entity-name F1 virtually flat ($0.9344 \rightarrow 0.9327$) and reaches
$93.93\%$ intent accuracy ($+1.92$\,pp over Naive multitask on Test2). In a
stratified ablation (omitted from Table~\ref{tab:main-stratified} for
brevity), removing input alignment drops Test2 intent accuracy from $92.77\%$
(Direct SFT) to $88.52\%$, confirming that behavioral priors are critical for
disambiguating tail queries.

\paragraph{MusicMind.}
On natural-language requests (Table~\ref{tab:ablations}), OneModel
consistently beats Naive multitask across every core-QP metric without
sacrificing unified modeling. The largest gains appear on entity F1
($+2.30\%$ relative, $0.7521 \rightarrow 0.7694$) and constraint F1
($+1.30$\,pp), where catalog knowledge from CPT and matched Main Search priors
resolve long-tail mentions and implicit preferences; intent accuracy
($90.60\%$), keyword F1 ($0.8288 \rightarrow 0.8317$), and usability
($83.23/100$) also edge higher.

\subsection{Training and Input Ablations}
\label{sec:exp-ablation}

Table~\ref{tab:ablations} establishes two findings: gated input alignment
prevents cross-interface negative transfer, and the probe-guided curriculum
unlocks the gains of music-domain CPT.

\paragraph{Schema and Gated Input Alignment.}
A Main Search-only model fails to generalize to MusicMind ($62.80\%$ intent,
$0.3188$ entity F1), yet unifying the output schema without aligning inputs
induces negative transfer on Main Search ($88.80\%$ vs.\ $91.72\%$ intent
accuracy) and lowers MusicMind usability ($81.26$). Adding gated input
alignment (Direct SFT) eliminates this regression, lifting Main Search intent
to $92.17\%$, MusicMind entity F1 to $0.7617$, and usability to $83.09$.
Ablating entity recall, consumption, and external data cues drops Main Search
intent by $5.18$\,pp (to $86.99\%$), confirming their necessity. In a separate
audit of $100{,}404$ semantically matched queries, the intent-alignment gate
cuts the feature mismatch rate by $26.75\%$ relative ($4.56\% \rightarrow
3.34\%$). Although newly injected Main Search priors slightly perturb
MusicMind intent boundaries under uniform Direct SFT ($87.60\%$), CPT and
curriculum training fully recalibrate and surpass all baselines ($90.60\%$).

\begin{figure*}[!t]
  \centering
  \includegraphics[width=0.86\textwidth]{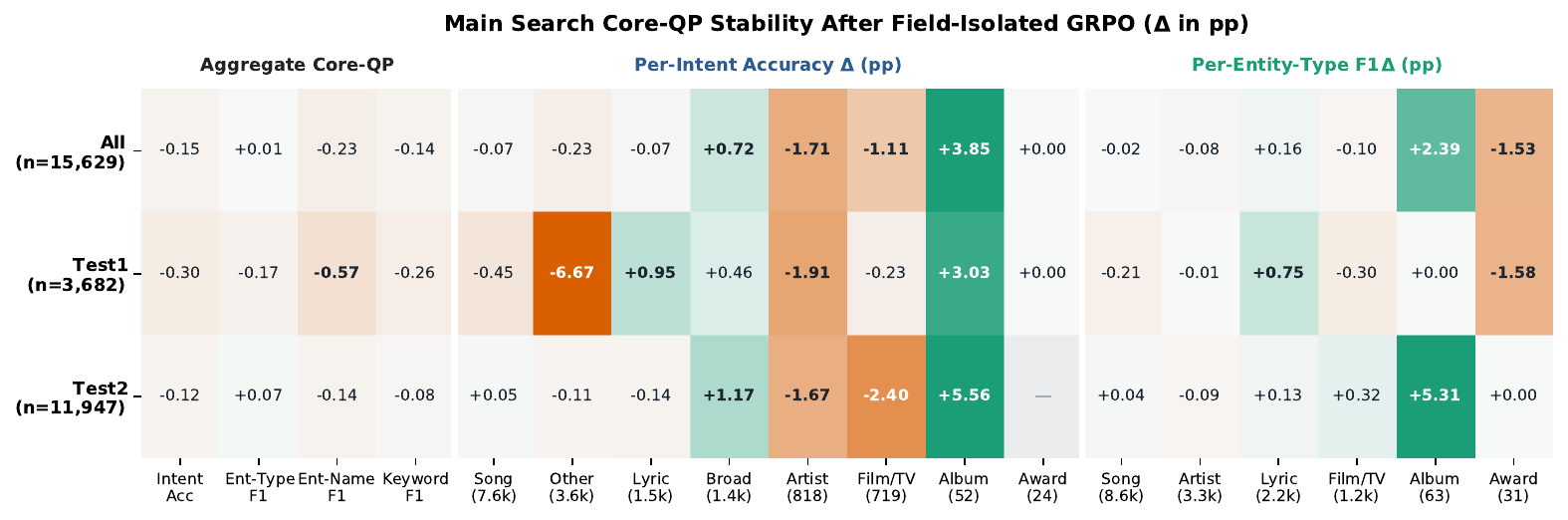}
  \caption{Main Search core-QP stability after field-isolated GRPO ($\Delta$ in pp relative to the CPT+curriculum SFT checkpoint) across aggregate metrics, all eight intent classes, and all six entity types on All, Test1, and Test2.}
  \label{fig:core-qp-heatmap}
\end{figure*}

\begin{figure}[!htb]
  \centering
  \includegraphics[width=\columnwidth]{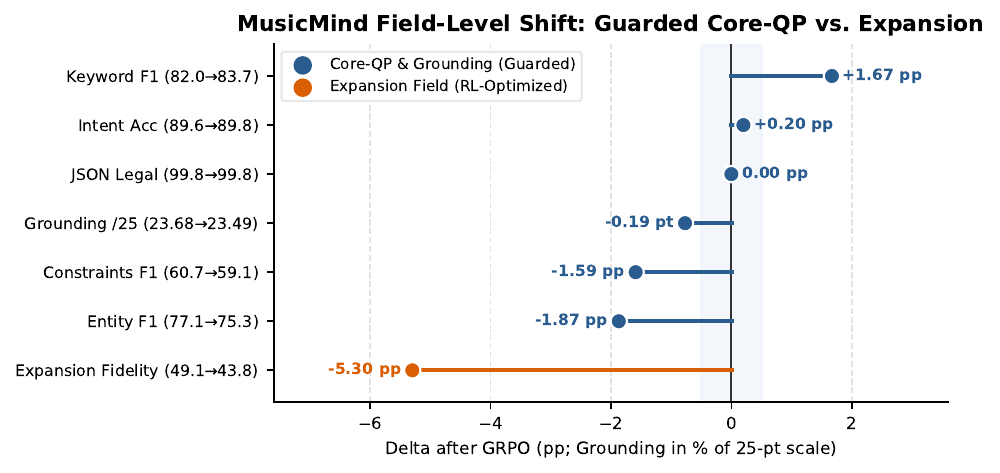}
  \caption{MusicMind field-level shifts after GRPO: guarded core-QP and grounding ($23.68\!\rightarrow\!23.49/25$; total $82.86$) in blue, RL-optimized \texttt{pred} in orange.}
  \label{fig:musicmind-lollipop}
\end{figure}

\begin{figure*}[!t]
  \centering
  \begin{minipage}[t]{0.325\textwidth}
    \centering
    \includegraphics[width=\linewidth]{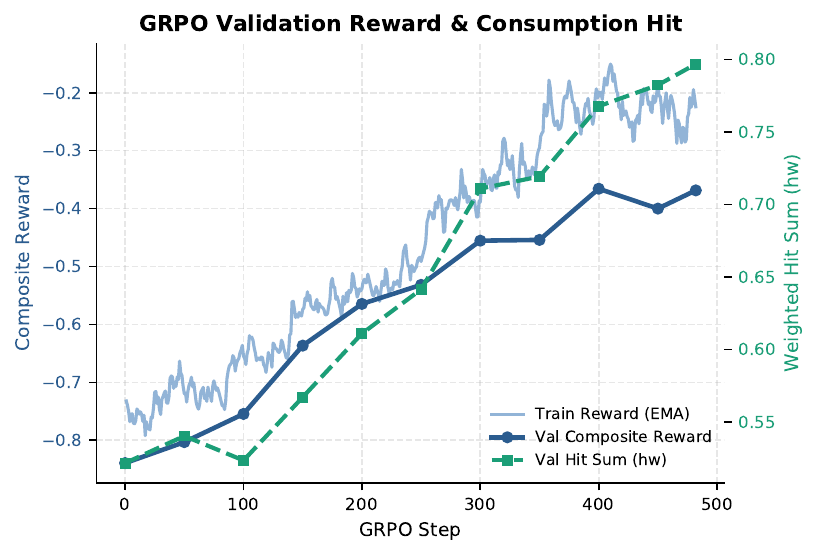}
  \end{minipage}\hfill
  \begin{minipage}[t]{0.325\textwidth}
    \centering
    \includegraphics[width=\linewidth]{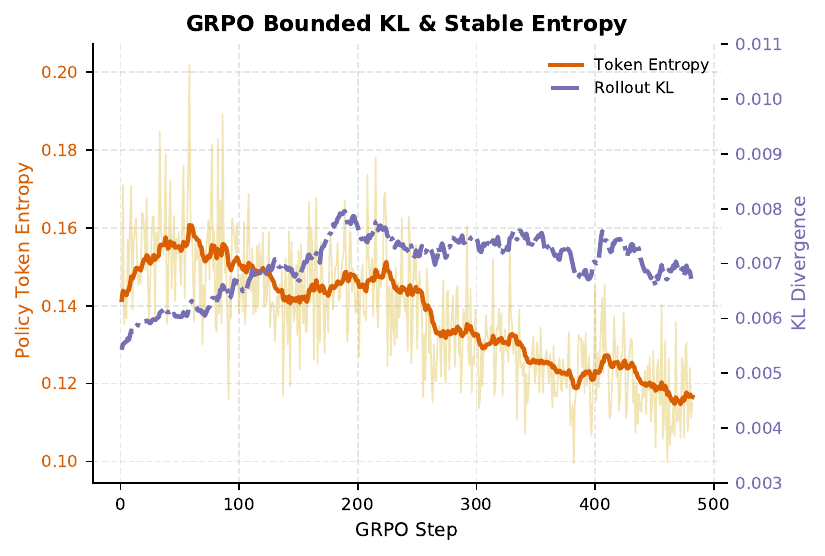}
  \end{minipage}\hfill
  \begin{minipage}[t]{0.325\textwidth}
    \centering
    \includegraphics[width=\linewidth]{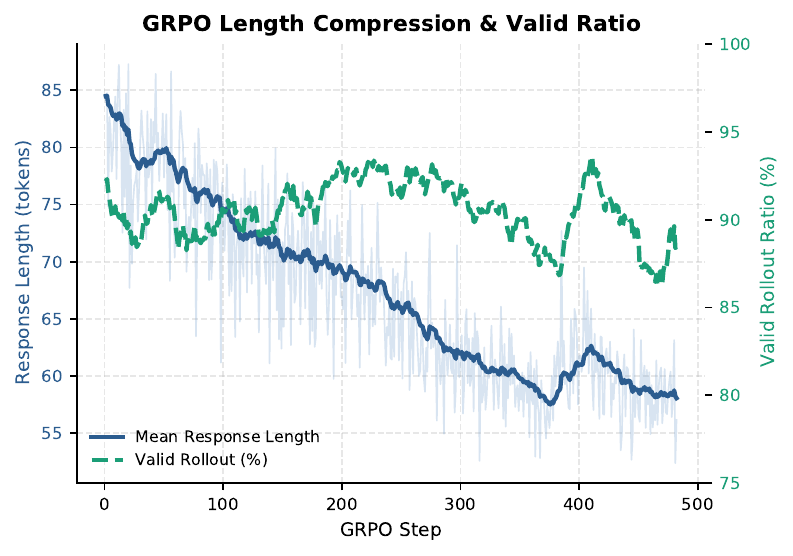}
  \end{minipage}
  \caption{GRPO training trajectories across RL steps: validation composite reward and weighted consumption hits (left), rollout KL divergence and token entropy (middle), and response length with valid rollout ratio (right).}
  \label{fig:grpo-dynamics}
\end{figure*}

\paragraph{CPT and Probe-Guided Curriculum.}
CPT and the dynamic curriculum are strongly complementary. CPT alone lifts
Main Search intent ($93.02\%$) and achieves the highest MusicMind usability
($83.56$), but stronger catalog priors shift entity-boundary calibration on
conversational phrasing, lowering MusicMind entity F1
($0.7617 \rightarrow 0.7304$). Conversely, the dynamic curriculum alone
sharpens entity ($0.7730$) and constraint ($0.6014$) F1 by prioritizing hard
parsing cases and downweighting suspected noise. Combining both in OneModel
recovers the CPT entity-F1 drop ($0.7694$) and delivers the best overall
balance across both interfaces.

\subsection{Field-Isolated GRPO Evaluation}
\label{sec:exp-exp}

\paragraph{Retrieval-Aligned Expansion.}
Field-isolated GRPO shifts query expansion from redundant constraint copying
to complementary catalog exploration (Table~\ref{tab:grpo-expansion}). It cuts
mean copy penalty $P_{\text{sim}}$ by $91.29\%$ and reduces baseline overlap
with $B_q$ while activating more effective paths across broader attribute
dimensions. Consequently, the composite reward rises by $+0.4355$ (remaining
slightly negative due to the fixed sparsity-induced noise penalty), lifting
expansion consumption coverage from $13.68\%$ to $19.65\%$ and weighted
consumption hits by $+41.54\%$ without inflating noise rate. Note that the
$\sim 74\text{--}75\%$ valid expanded rollout rate reflects the fraction of
queries triggering non-empty expansions rather than syntax errors, as overall
JSON legality remains $99.8\%$.

\begin{table}[!t]
  \centering
  \caption{Offline retrieval-aligned expansion outcomes and popularity-tier breakdown ($n=1{,}000$).}
  \label{tab:grpo-expansion}
  \small
  \setlength{\tabcolsep}{3.5pt}
  \begin{tabularx}{\columnwidth}{>{\raggedright\arraybackslash}Xccc}
    \toprule
    \multicolumn{4}{@{}l}{\textbf{Retrieval-aligned expansion}} \\
    Metric & SFT & + GRPO & Change \\
    \midrule
    Valid expanded rollouts (\%) & 74.00 & \textbf{74.70} & $+0.70$\,pp \\
    Has expansion (\%) & 74.80 & \textbf{75.00} & $+0.20$\,pp \\
    Composite reward & $-0.4609$ & \textbf{$-$0.0254} & $+0.4355$ \\
    Expansion consumption coverage & 0.1368 & \textbf{0.1965} & $+5.97$\,pp \\
    Weighted hit sum $\sum w_s$ & 0.8262 & \textbf{1.1694} & \textbf{+41.54\%} rel. \\
    Overlap rate with $B_q$ & 0.1909 & \textbf{0.1645} & \textbf{$-$13.83\%} rel. \\
    Noise rate & 0.9747 & 0.9730 & $-0.17$\,pp \\
    Path diversity & 0.7863 & \textbf{0.8220} & $+0.0357$ \\
    Distinct dimensions & 2.69 & \textbf{3.34} & $+0.65$ \\
    Effective paths & 4.05 & \textbf{4.75} & $+0.70$ \\
    Copy penalty $P_{\text{sim}}$ (non-zero queries) & 0.1378 (102) & \textbf{0.0120 (9)} & \textbf{$-$91.29\%} \\
    \midrule
    \multicolumn{4}{@{}l}{\textbf{Expansion coverage by popularity tier}} \\
    Head & 0.1287 & \textbf{0.2181} & $+8.94$\,pp \\
    Mid  & 0.1359 & \textbf{0.1973} & $+6.14$\,pp \\
    Tail & 0.1400 & \textbf{0.1900} & $+5.00$\,pp \\
    \bottomrule
  \end{tabularx}
\end{table}

\begin{table}[tb]
  \centering
  \caption{Qualitative multi-path expansion cases comparing SFT and field-isolated GRPO.}
  \label{tab:qual-cases}
  \small
  \setlength{\tabcolsep}{4pt}
  \begin{tabularx}{\columnwidth}{l>{\raggedright\arraybackslash}Xc}
    \toprule
    Model & Expansion output & Reward \\
    \midrule
    \multicolumn{3}{@{}l}{\textbf{``Chinese classic oldies''}} \\
    SFT & 1 path copying primary constraints (\texttt{classic}, \texttt{oldies}) & $-$2.13 \\
    GRPO & 5 complementary paths: \texttt{nostalgic+pop} / \texttt{classic+pop} / \texttt{golden hits} / \texttt{1980--1999} / \texttt{1990--1999} & \textbf{$+$2.58} \\
    \midrule
    \multicolumn{3}{@{}l}{\textbf{``youth songs''}} \\
    SFT & 3 duplicate paths with ``youth songs'' as the theme & $-$1.09 \\
    GRPO & 5 distinct paths: \texttt{campus} / \texttt{nostalgia} / \texttt{Mandarin+youth} / \texttt{graduation} / \texttt{inspirational} & \textbf{$+$3.39} \\
    \bottomrule
  \end{tabularx}
\end{table}

Coverage improves across all popularity tiers with a clear head-to-tail
gradient ($+8.94$\,pp head vs.\ $+5.00$\,pp tail), as denser logs on head
queries provide lower-variance rewards while tail queries still benefit.
Qualitative examples in Table~\ref{tab:qual-cases} confirm this shift: for
\emph{``Chinese classic oldies''} and \emph{``youth songs''}, SFT collapses to
copied or duplicated constraints, whereas GRPO constructs five complementary
paths spanning mood, genre, theme, and era.

\paragraph{Core-QP Stability.}
Figure~\ref{fig:core-qp-heatmap} shows that field-isolated GRPO preserves Main
Search core-QP performance: all four aggregate metrics shift by at most
$0.23$\,pp overall. High-volume intents and entity types (e.g., \texttt{Song},
\texttt{Other}, and \texttt{Lyric}) remain virtually unchanged, while
\texttt{Broad} intent accuracy rises by $+0.72$\,pp ($+1.17$\,pp on Test2),
indicating beneficial spillover from broad-query RL; larger swings appear only
in low-support buckets such as \texttt{Album} ($n=52$/$63$) and Test1
\texttt{Other} ($n=60$).

On MusicMind (Figure~\ref{fig:musicmind-lollipop}), guarded core-QP metrics
remain largely stable or improve: JSON legality stays at $99.8\%$,
reference-free grounding holds virtually unchanged, and both intent
($+0.20$\,pp) and keyword F1 ($+1.67$\,pp) rise. Although shared weights under
Main Search broad-query RL induce modest shifts against static teacher labels
on entity ($-1.87$\,pp) and constraint ($-1.59$\,pp) F1, stable grounding and
the end-to-end gains below point to stylistic divergence from teacher phrasing
rather than semantic degradation. As expected, only the unguarded expansion
field (\texttt{pred}) shifts substantially ($-5.30$\,pp in teacher fidelity).

\paragraph{MusicMind End-to-End Quality.}
On $600$ production-sampled MusicMind queries, end-to-end LLM-judge ratings
($5$-point scale, using an independent judge prompt distinct from annotation)
rise from $4.15$ (deployed prompt chain) to $4.41$ (SFT) and $4.51$ (GRPO).
Together with offline retrieval gains and the unbiased online consumption lift
(Section~\ref{sec:exp-online}), this confirms that the drop in teacher
expansion fidelity reflects a beneficial shift: optimizing against live
catalog retrieval and post-search consumption yields higher user satisfaction
than imitating static teacher annotations.

\paragraph{Optimization Dynamics.}
Figure~\ref{fig:grpo-dynamics} rules out common RL failure modes: steady
validation reward and hit gains confirm genuine retrieval alignment rather
than reward hacking (left), bounded KL and stable token entropy indicate
absence of policy collapse (middle), and slightly shorter responses show that GRPO prunes redundant paths instead of inflating output length while
preserving rollout validity (right).

\subsection{Online Production A/B Tests and Latency}
\label{sec:exp-online}

\begin{table}[b]
  \centering
  \caption{14-day online A/B results. All lifts vs.\ production baselines are significant ($p<0.05$); Main Search latency denotes avg.\ live inference time.}
  \label{tab:online-ab}
  \small
  \setlength{\tabcolsep}{3.5pt}
  \begin{tabularx}{\columnwidth}{>{\raggedright\arraybackslash}Xlrc}
    \toprule
    Treatment / Scope & Metric & Outcome & Latency \\
    \midrule
    \multicolumn{4}{@{}l}{\textbf{Main Search} (vs.\ Deployed BERT, $3.63$\,ms avg.)} \\
    All intents (T+1 + cache) & CTR & $+0.32\%$ & $196.52$\,ms \\
                              & CVR & $+0.35\%$ & (live INT4) \\
    \addlinespace[2pt]
    Broad (expansion)         & CTR & \textbf{+3.30\%} & $196.52$\,ms \\
                              & CVR & $+1.92\%$ & (live INT4) \\
    \midrule
    \multicolumn{4}{@{}l}{\textbf{MusicMind} (vs.\ Prompt chain: $28.37\%$, $1$--$2$\,s\,$+$\,$50$\,ms)} \\
    OneModel (SFT)            & Eff.\ cons. & $32.60\%$ ($+14.91\%$) & $\sim 500$\,ms \\
    OneModel-GRPO             & Eff.\ cons. & \textbf{33.81\% (+19.18\%)} & $\sim 500$\,ms \\
    \bottomrule
  \end{tabularx}
\end{table}

Over a 14-day online A/B test covering $10\%$ of Main Search traffic and
$50\%$ of MusicMind traffic, OneModel delivers statistically significant
($p < 0.05$) engagement and consumption gains within production serving
budgets (Table~\ref{tab:online-ab}). On Main Search,
the self-hosted INT4-quantized 4B model averages $196.52$\,ms per live
inference versus $3.63$\,ms for the legacy BERT parser; combining INT4
quantization with T+1 offline precomputation and online caching absorbs this
overhead on head and repeat traffic while keeping live inference within our
$\sim 200$\,ms budget. Across all intents, OneModel yields $+0.32\%$ CTR and
$+0.35\%$ CVR overall. On broad queries, where legacy synonym rewriting
struggles, multi-path semantic expansion drives $+3.30\%$ CTR and $+1.92\%$
CVR lifts (over $10\times$ the all-intent CTR gain).

On MusicMind, replacing the multi-stage prompt chain ($28.37\%$ Effective
Consumption Rate; $1$--$2$\,s external LLM plus $50$\,ms Main Search check)
with self-hosted OneModel (SFT) raises Effective Consumption Rate to $32.60\%$
($+14.91\%$ relative) and cuts serving latency $2$--$4\times$ to $\sim 500$\,ms.
Deploying OneModel-GRPO further lifts Effective Consumption Rate to $33.81\%$
($+19.18\%$ relative) at the same $\sim 500$\,ms budget, delivering pure
quality gains with zero added serving latency.

\section{Related Work}
\label{sec:related}

\paragraph{Unified and Music-Domain Query Understanding.}
Industrial query understanding (QU) has long relied on multi-stage encoder
pipelines such as BERT~\cite{bert19} for intent classification, entity
recognition, and query suggestion~\cite{spotify23}, which struggle with
surface-form noise, incomplete prefixes, and exploratory
requests~\cite{amazonmusic26,secret26}. Recent work consolidates multiple QU
tasks into unified generative LLMs, including QP-OneModel for Xiaohongshu
search~\cite{qpone26}, LinkedIn's structured QU and job understanding
frameworks~\cite{linkedinQU26,linkedinjob26}, and explicit intent modeling in
e-commerce and flight search~\cite{ebay26,skydistill26}. In music search,
Zvuk~\cite{zvuk26} applies LLMs to translate natural-language queries into
playlists at scale. Unlike these systems---which target a single query modality
or interface---OneModel unifies two heterogeneous production interfaces (short
keyword Main Search and conversational MusicMind) with under $1\%$ verbatim
query overlap, addressing asymmetric supervision and sparse behavioral logs
through bidirectional schema unification and gated prior
retrieval~\cite{cormack09,dyknow26}.

\paragraph{Domain Adaptation, Behavioral Priors, and Curriculum Learning.}
Continual pretraining on domain text improves specialized entity
coverage~\cite{gururangan20}, while retrieval-augmented behavioral cues help
disambiguate ambiguous search intents~\cite{dyknow26,karma26}. However,
combining heterogeneous data sources and noisy implicit or LLM-generated labels
frequently causes negative transfer~\cite{linkedinjob26,llmclick26}. Prior work
harmonizes LLM judgments with click logs~\cite{llmclick26} or dynamically gates
retrieved knowledge~\cite{dyknow26}. We show empirically that schema
unification without input alignment induces severe regression, and that
music-domain CPT alone perturbs entity-boundary calibration on natural-language
queries. OneModel resolves both via a two-gate retrieval prior and a
single-pass forward probe that distinguishes high-uncertainty hard cases
(weighted via a focal-style score~\cite{focalloss17}) from low-entropy
suspected noise without discarding genuine long-tail examples.

\paragraph{Retrieval-Aligned RL for Query Expansion.}
Because semantic plausibility does not guarantee catalog retrieval utility,
recent search systems optimize query rewriting and planning with reinforcement
learning grounded in search feedback~\cite{grpo24,probeplan26,relsum26}.
Examples include demand-aware video query rewriting~\cite{wewrite26},
multi-task faceted preference alignment~\cite{genfacet26}, and search-aware RL
for multi-component game QU~\cite{roblox26}. Token-level loss masking has also
been used to isolate reasoning from retrieved tokens in search
RL~\cite{searchr1}. OneModel extends this paradigm to a unified multi-field QU
schema: rather than applying unconstrained RL across all outputs, our
field-isolated GRPO masks policy and KL updates exclusively to expansion tokens
while adding a core-QP anti-hacking guardrail, allowing live retrieval and
post-search consumption optimization to transfer across interfaces without
destabilizing core parsing.

\section{Conclusion}
\label{sec:conclusion}

We presented \textbf{OneModel}, a unified 4B generative query understanding
model deployed in production across NetEase Cloud Music's Main Search and
MusicMind interfaces. By combining bidirectional schema and gated feature
alignment, music-domain CPT with a probe-guided curriculum, and field-isolated
GRPO against live catalog retrieval and post-search consumption, OneModel
bridges short keyword parsing and natural-language semantic expansion within
a single serving stack.

Across offline benchmarks and production A/B tests, two takeaways stand out.
First, schema unification alone induces negative transfer; gated behavioral
priors and curriculum re-weighting are required to unlock domain CPT gains,
lifting Main Search intent accuracy to $93.20\%$ (vs.\ $87.63\%$ for deployed
BERT) and MusicMind entity F1 by $2.30\%$ relative. Second, isolating GRPO
updates to expansion tokens with a core-QP guardrail raises broad-query
expansion coverage from $13.68\%$ to $19.65\%$ while keeping Main Search
core-QP metrics within $0.23$\,pp. Online, OneModel lifts Main Search CTR by $+0.32\%$ overall ($+3.30\%$ on broad queries) within a $\sim 200$\,ms latency budget (INT4 with caching), and raises MusicMind Effective Consumption Rate by $+19.18\%$ relative ($28.37\% \rightarrow 33.81\%$) while
cutting latency to $\sim 500$\,ms.

%% TODO: presenter biography (~100 words, not counted toward the page limit).

\FloatBarrier

\end{document}